\documentclass[11pt]{article}

\usepackage[a4paper, margin=2.5cm]{geometry}
\usepackage{graphicx}

\usepackage{fontspec}
\usepackage{microtype}
\usepackage{titlesec}
\usepackage{enumitem}

\usepackage{tabularx}
\usepackage{booktabs}
\usepackage{multirow}

\titlespacing*{\section}
{0pt}{0.5em}{0.3em}

\titlespacing*{\subsection}
{0pt}{0.4em}{0.2em}

\titlespacing*{\subsubsection}
{0pt}{0.5em}{0.2em}

\setlist{itemsep=0em, topsep=0em}

\usepackage{csquotes}
\usepackage[style=apa,autocite=inline, doi=false,url=false,hyperref=false,uniquename=false]{biblatex}
\let\cite\parencite

\begin{document}

\title{Research Through Imagination: Self-Actualisation as the Antidote to Generative Banality}
\author{Michael Heron and Miriam Sturdee}
\date{}

\maketitle 

\section{Abstract}

Generative artificial intelligence excels at producing statistically conservative, 'good enough' outputs at scale.  We argue this poses an existential threat to consensus-driven, convergent intellectual domains, swamping the broader knowledge commons in a slurry of generative banality. In contrast, divergent creative and scholarly practices rely on human interiority, intentionality, and discernment to explore the liminal and the unoptimizable. 

To hold space for the primacy of human agency as it finds purchase amongst an increasing focus on automated research, this paper introduces Research through Imagination (RtI) as a distinct methodological paradigm.  We see this as departing from positivist models of research through information, as well as from traditional artistic and design research positions.  We argue for the researcher's own self-actualisation and sharpened epistemic discernment as the primary deliverable of inquiry.  We believe RtI thrives in those areas focused on treating produced artefacts merely as trace evidence of inaccessible futures. 

Operating across reflexive, situated, and intrinsically motivated registers, RtI is evaluated by whether its object of inquiry remains unobservable, its judgements inspectable, and its imaginative framings transferable to others. 

Ultimately, we argue that RtI provides a rigorous framework for academic and creative resistance, ensuring that human curiosity continues to be the primary determinant when it comes to which possibilities are most worth realising.

\section{Insights}

\begin{enumerate} 
\item Most intellectual domains lean towards being convergent towards consensus or divergent towards disruption - those that are more consensus driven face the greatest existential challenge from generative AI.
\item Research through imagination, as opposed to positivist models of research through information, offers us a way to harness divergent creative disciplines towards the goal of self-actualisation as research method.
\item The 'original accident' of generative AI is unlikely to be as stark as human extinction, but rather a rapid corrosion of the knowledge commons and a merging of imaginative outputs into a generative slop of 'the banal'.
\end {enumerate} 

\section{Introduction}

The inaccurate and misleading branding exercise that is 'artificial intelligence' has dominated popular discourse for several years now.  It has acted in many ways as the overwhelming texture of intellectual life, often taking the form of a low-grade anxiety that colours perceptions of the future in shades of angst and uncertainty.  The early promises associated with artificial intelligence have largely failed to materialise, but that has not resolved our collective sense of dread.  Generative processes, as the industry moves from hype towards meaningful operationalisation, seem more embedded than ever.  We have seen an increasing number of generative processes take firm root at the heart of numerous disciplines.  The role of the human in our intellectual lives has never before seemed quite so precarious.  

And yet, we see along with this an aggressive push-back against any hint of the artificial in the areas of creative life that have been most associated with the importance of the authentic human experience.  We see this most markedly in the domains of design, in art, in game production, in music, and in the creation of literature and poetry.  The general label of 'AI slop' - a largely vibe based dismissal of perceived generative overreach - has become its own mark of a cultural counter-reaction to the algorithmic as it encroaches onto the world of human self-actualisation.  It may be overstating this a little, but as a general review of the discourse - people hate AI.

What explains this peculiarly bipolar response to AI outputs?  How can it be so enthusiastically embraced by some sectors while so uniformly reviled by others?  To what extent is hate a sustainable currency through which a lasting counter-revolution may be funded?  And what is likely to lie in a future where the energy of hate has been expended and those holding the purse-strings look for ever-greater yields from their investments?

It may seem like a dark horizon for many, but we have reason to be optimistic as we grow ever wiser as to the epistemic limits of generative AI as a technology.

\section {Convergence and Divergence}

We might be able to resolve this seeming contradiction by examining the nature of the outputs produced through generative AI.  The effectiveness of AI as a replacement for human inventiveness is rarely sold on the idea that its outputs are creatively better than what humans can produce.  Instead, it is often an argument of efficiency - of the relative ease of production as opposed to the quality of insight.  If the highs of expression remain accessible only to humans - and there is reason to believe that is the case - then where we see the largest impact of AI is in its ability to produce reliable mediocrity at scale.  The largest pivot point in AI adoption tends to come not when the technology  can produce better results but rather when it can produce \textbf{good enough} results at speed and costs that are lower than that of humans.

The bipolarity of the response lies in that conception of 'good enough'.  The specific cadence of that answer is something that modulates based on the fundamental needs of those for whom the outputs are supposedly in service.   We can perhaps look at this as an issue of 'convergence' versus 'divergence', and the mechanisms of generative AI that work, or not, towards these goals.

Convergence is where generative processes thrive - towards the cultural median, towards the statistically reasonable, and towards the hauntological evocation of the familiar \cite {heron2026hauntology}.   In many areas of imaginative life this would be considered a morbidity - a failure of soul and spirit that fundamentally undercuts the value of imaginative work.   However, this is exactly what we hope for in certain domains of knowledge.  Sometimes, what we want is the reliable and familiar.  Confabulation and hallucination are useful tools for exploring the liminal peripheries of our imaginative world, but they are poor vehicles to carry us into less fantastical territory.

Consider for example the field of user interface design.  While innovation and experimentation is common, novelty is rarely what the average end-user wants from an interface they already use.  Most of us, when sitting down to use an application simply want it to behave the way all our other applications behave.  We prize consistency of layout, coherence of interface metaphors, and reliability of our work-flows.  Few of us are especially tolerant of unilateral, non-consensual adjustments to our hard-earned muscle memory.  Changes in interface metaphor, or interaction paradigms, often provoke the same weary response as an unexpected tax bill.  We groan, because an unanticipated cost has to be borne to go back to our normal.  Even simply changing where an option is to be found in a submenu can be a source of irritation.   While many of us bemoan individual UI quirks in our applications, few of us want radical innovation even if we are assured 'we'll love it when we get used to it'.  We want the interface of today to look very much like the interface of yesterday, and for it to work like all the other applications of yesterday with which we are familiar.  We seek, in other words, the comfort of convergence.  Convergence is built on cognitive affordance.  It's built on expectation.  It's built on our anticipation of the average.  Good enough is good enough.

We see a similar trend in software engineering - while we prize efficiency of performance we also stress interoperability, common standards, set protocols, and coherent APIs and coding conventions.  We generally do not approve, as software engineers, of radical experimentation with code and coding culture.  Our industry is built on the power of algorithms, of design patterns, of virtualization, and cross-interoperability. All of this, again, stresses convergence.   Software engineering is a discipline of agreement - of everyone placing their shoulder to the common wheel in service of the common good.

The nature of generative AI is convergent - much of the innovation in frontier model development is based on finding ways to increase reliability and stability while excising hallucination and fabulation.  The goal is to resolve down to a product that can consistently and safely output the statistically conservative - that safe terrain where technology becomes a tool, and legal liability becomes manageable.   While there is nothing inherent to the design of generative AI that requires its submission to 'reasonableness', it is clear no major developer is currently interested in exploring the dangerous hinterlands of the liminal.  As frontier development moves from being explorative and starts to focus on operationalizability, we'll see these tendencies more deeply embedded.  Embedded to the point it becomes difficult to imagine or implement a generative future that is not profoundly hauntological, forever circling the intellectual gravity well of popular consensus.   It must be stressed that no discipline is a monoculture and they never fit a convenient binary - but the expressive heart of intellectual work heavily trends towards these extremes.

What generative systems can do today, they will do tomorrow - hopefully better, likely faster, ideally cheaper.   The variability of frontier AI will continue to constrict - generative AI converges towards convergence.  Convergent disciplines will continue to benefit from this process.  This is the area most at risk from obsoleting human agency - craft, as a human endeavour, is under existential attack.  

This is, we admit, a somewhat alarming prediction regarding the trajectory of generative AI.  It is easy to look at this and feel a sense of mounting despair.  And yet, we remain hopeful - even enthusiastic - about the fate of human creativity in a world where generative AI is simply a layer baked in to all our tools.  Convergence may run the risk of obliterating the value of intellectual craft, and we can see it reshaping the labour market with regards to cultural production.  What it does not reach is the ontological condition that makes art worthwhile.  It cannot offer meaningful comment on human interiority because it has no mechanism for interrogating that landscape.  

Art is a discipline that is almost fully embedded in the \textbf{divergent},  and increasingly, what generative AI reveals is the genuine value of human creativity in the face of the consistent.  Divergent disciplines stress novelty, rupture, innovation, and the transgressive exploration of the liminal and peripheral.  They are most appreciated when they show us the contours of our experiences in ways that we may not have considered ourselves.    Cruz is said to have argued that art should comfort the disturbed and disturb the comfortable.   Generative AI by contrast is an engine for comforting the comfortable.   It cannot, by and large, give us a version of experience that is not some variation of what we have seen before.  For that, we require human agency, human interiority, and human authenticity.

Generative AI, for all its flaws and limitations, represents a full-body contact version of disruption to imaginative and intellectual life.  It is rewriting the foundations of what it means to know things and to discover things.  AI is making remarkable advancements in mathematical proofs, in biomedical research, in formal logic, software design, and in the quest for the stars.   Its contributions though are viscous - largely constrained to oleaginously seeping into the knowledge gaps that human prioritization has so far judged unworthy of deeper attention.  Generative solutions to research problems are a noteworthy output, but often an answer to a question nobody previously cared to ask. 

It still lacks that fundamental human quality that we most prize in the explorations of the divergent - the irreplaceable expression of human \textbf{discernment}.   Our  intellectual life is undergoing a state change, and it is in these twin glimmers of hope - divergence and discernment - that we see the brightest guiding stars for our future lives as academics.   Much of what we do as scholarly practice can perhaps be described as a kind of 'research through information'.  What is needed is something perhaps a little more audacious and even discomfiting -- a shift towards 'research through imagination' as a primary  practice embedded in our professional lives.  Research as a discipline focuses rightly on robustness, incremental progress, and addressing dominant knowledge needs.  That though seems limited in a future world of the generatively mundane.  Perhaps, we argue, that research should hold self-actualisation as one of its most treasured outcomes.

\section{The Case for Humanity}
The news finds much to revel in with regards to generative AI.  Many column inches are spent  increasingly frightening the general population with stories about being sidelined, replaced, or simply annihilated.  Such edge-case positionality - and unironic doomerism - is unhelpful in actually imagining what an integrated world actually looks like. We, as humans, have created a tool -- and Generative AI is simply a tool -- to automate many processes that we see as boring, necessary, but requiring little if any human intervention. The problem comes with pushing the boundaries of what constitutes a tool, and what we intend to do with this tool.  Ultimately, technology and innovation should benefit humanity, and, by proxy and with more-than-human intent the biological world around us. When this tool starts encroaching onto that which we find enjoyable, employable, and meaningful, we then need to question the fundamental assumption of value at the core of operationalised generative AI.  We should not be deceived by its seeming omniscience - that is an agreeable illusion spun from faerie gold. This is not to say we should not be playful in our experimentation with Gen-AI, nor should we see it as a moral good to push its limits and potentials.  We need to acknowledge that there is still much that it cannot do, and that at its core it lacks the capacity for true innovation.

Almost all human culture is in some way a remix of what has come before -- the literary critic Harold Bloom once spoke of this as the idea of 'belatedness' -- that all things worth saying have already been said \cite{bloom1997anxiety}.  Generative AI is a way for us to blithely accept belatedness without anxiety.  That results in the acceptance of the banal as the peak of creative expression.  However, that neglects the more interesting ways in which culture is remixed by the genuinely innovative - in unexpected juxtaposition, in creative subversion, and in the linking together of the incompatible in joyful and meaningful ways.  Even in the mathematically infinite possibility of thoughtless permutation,  the ineffable discernment of human judgement is fundamental to recognising the sparkle of value that glints amongst the endless undifferentiated sludge of the unremarkable.

Already on platforms which house artistry and human creativity, we are seeing a push to evidence human touch, creation, and output.  We see disgust at content being mislabelled or tarnished with the AI `brush'. Much as the advent of digital music came alongside a return to a love of vinyl long-playing records and 45s, the advent of AI `creation' has led to a renaissance of hand-made and `authentic' human output. We are taking pleasure in the process of creation, buying into hand-made crafts, and valuing the time that someone has spent in honing their talent over many hours of practice. Despite the horrors of copyright led by the consumption of digital content for the AI machine, it is possible that the problem may be part of a new solution.

Perhaps here we might see an invocation of Paul Virilio's conception of the 'original accident' \cite{virilio2007original}.   Every new technology simultaneously invents its own specific catastrophe.  The first car created the first car accident.  The first computer created the first computer crime.  It's not clear yet what original accident is to be found in generative technologies, but it is perhaps in its own strict adherence to the median.  

We might frame much AI output here as a kind of intellectual junk mail, an endless wave focused on extracting maximal human attention for minimal human cost.   The value of much human ephemera lies in its intentionality - that it is forever bound to a human context and cost, even if that cost is merely inconvenience.  The hastily scrawled postcard, the hand-written letter, the physically recorded mix-tape.  Their value is in the fixing of impermanent affection in transient forms.  We care about these things, because those that made them cared about them.  Human affection is not transactional, but it is governed by a simple equation - the amount of care I invest is proportional to the amount of care you invested.  Why should I be willing to engage with art that nobody cared enough to create?

Such ephemera represent the capture of human imagination as peripheral, marginal acts of everyday imagination.  'I thought of you', is the love letter at the heart of all intentionality.  That letter is one that generative algorithms can never convincingly write.

\section{Research through Imagination}
We position RtI as a practice of becoming. The focus is not on the production of artefacts for later analysis, but a documentable change in discernment - a phase shift in what a researcher can perceive, notice, and judge.  This is not intended as a by-product of the work but rather the work's primary epistemic deliverable.  Discernment is sharpened through contemplative attention - non-instrumental consideration of imaginaries that cannot yet be accessed.  We might think of this as a way of holding space for currently lost, or perhaps misplaced, futures.  This method identifies unattainability as a temporary condition which risks becoming permanent through a collapse of the perceivable path to its actualisation.   This is perhaps where convergence as an output of generative AI does its most corrosive damage.  A system trained only on what exists will not merely reproduce it, but progressively make invisible any path by which an alternative may even be conceptualised.  Research through imagination is an exploration of the unoptimizable - where value is embedded in the fact of its lack of current utility.  RtI is not a prediction of future operationalizability but rather a continual reinforcement of the fact that destinations have a value independent of their realization. 

In research through imagination, the artefact is trace evidence of a future we cannot yet reach - the auditable residue of an attempt to open a path towards an inaccessible imaginary.  RtI complements design research and artistic research without being reducible to either because the three practices locate their yields in different places.  Artistic research embeds its yield in conceptual inquiry carried out by trained artistic practice.  Design research's yield is in the artefact, its documented particularities, and the annotations permitted by theory.  In RtI the output is self-actualisation itself - a shift in the researcher's discernment.  Any produced artefacts are mementos brought back from an exploration of a world of the mind.  

Self-actualisation, in the sense that we use it, names the condition in which inquiry is pursued because it places the researcher's own epistemic capacity as the central stake of practice.  It operates simultaneously in three registers:

\begin{enumerate} 
\item Reflexive, where the researcher is an instrument rather than a conduit.  Their centrality is part of the intellectual apparatus rather than a contamination.
\item Situated inquiry, where knowing is integral to its knower, and does not survive unscathed in abstraction from the first-person perspective.
\item Intrinsic motivation, in which the value of the outcome is based on personal curiosity and interior exploration rather than with the aim of satisfying external metrics.  The question matters, because the question - and the terrain explored to answer it - is one of personal import.
\end {enumerate}

Three tests follow for RtI as a distinct category.  The object of inquiry must not yet be observable - the actual may be the departure point, but never the terminus.  The discernment must be inspectable, leaving a record of judgements exercised and revised.  And the result must be transferable - likely with some degree of epistemic erosion - outside of the context of the author.  It must suggest a framing another can adopt, outline a possibility that has not yet been articulated, or offer an expressible imaginary that others can inhabit and rework.  The third of these is the most vital - it is what distinguishes RtI as practice.   

Concepts of this nature are sometimes viewed with some skepticism in the 'harder' STEM disciplines.  Design fiction is occasionally dismissed as mere creative writing.  Speculative fiction is sometimes diminished as a form of wishful (or actively anti-wishful) thinking.   Games as a tool for generating meaningful data regarding engagement are seen as woolly and unconvincing.  Autoethnography is seen as lacking rigour, autobiography as lacking transferability.  The examples are endless -- war-gaming in scenario planning; counterfactual historical analysis; biomimicry in engineering.  All have their supporters, and much meaningful work is produced, but they are easily dismissed by those that just want to see the numbers \cite{soden2024evaluating}.  

The core clash here is epistemological, between those that believe valid knowledge only comes from empirical and quantified verification, and those that believe that meaning, context and subjective interpretation are important vectors of inquiry \cite{gamboa2024more}.

There is a common element to all of these examples -- they emphasize the power of imagination, rather than information, to help make sense of an often confusing and discomforting world.  A rigorous focus on the measurable and the verifiable is important, but it can obscure the value that comes from running alternative futures through the engine of human ingenuity.   We propose this new methodological approach (or collection of approaches) as an intervention that creates a model of research that unashamedly makes human sentiment, imagination and discernment the core deliverables.  We see a knowledge gap -- or perhaps, a confidence gap - that almost demands a research framework of this nature.  

The areas where human imagination tends to thrive are in ambiguity and uncertainty - in the areas of creative endeavour where there are no easy answers, no convenient precedents, and no body of common knowledge.  Many research practices permit exploration and interrogation of these complexities -- the framing of a wicked problem may well be the mechanism by which we begin to civilize it.  Sketching, speculation, confabulation, and play -- these are all mechanisms for transitioning through a complex solution space that is only truly manipulable in imagination \cite {sturdee2026manual}.   If research through information is the primary way in which we can explore the contours of the realisable, research through imagination is the tool through which we can uncover which possibilities are most worth realising.  

\section{Conclusion}

The message here is that we can -- and must -- now live alongside generative AI and its fellows, but there is no replacement for the human work of deciding what is worth making.  We position Research through Imagination as a new approach to live alongside what is increasingly becoming research via automation.  We see our contribution in this article as the start of a conversation, rather than the conclusion of one.   

The title of this article makes a strong claim, and we should make sure that message is properly articulated.  Banality is not a property of algorithms per se - it's the inevitable result of what happens when a system is automated towards the statistically conservative.  It's a byproduct of having 'no skin in the game'.  Self-actualisation in the framing of this paper is the opposite condition - inquiry in which the researcher's own capacities are what is at risk.  Constraints on human discernment is vandalism of the epistemic frame in which we function.  We can hold open space for the future by placing ourselves at the crux - a place of resistance that exists most prominently in the imagination. 

There remain many question marks over the extent to which RtI can  cohere as a method versus becoming a collection of loosely intellectually compatible vibe-based practices.  We believe the answer to this lies in the second and third of the tests we propose above.  The outputs of RtI should not be evaluated against generalisability or the researcher's self-reporting of insight.  They should be evaluated by what interior exploration makes available to others, and by whether an interpretative path is inspectable.  Where research through information stresses convergence between the observable world and our understanding of it, Research through Imagination offers the opportunity to explore divergence as a routine mechanism for intellectual work.   We see this as being a powerful framework for safeguarding human agency and relevance in a future where generative AI threatens to drown human value in an endless, unyielding slurry of the unloveable and the unremarkable.

\footnotesize
\setlength\bibitemsep{0.1em} 
\printbibliography


\end{document}